\documentclass[11pt,a4paper]{article}
\usepackage[margin=23mm,top=21mm,bottom=22mm]{geometry}
\usepackage{amsmath,amssymb,amsthm,bm,booktabs,graphicx}
\usepackage{xcolor,pict2e}
\definecolor{sea}{HTML}{007B76}
\definecolor{rust}{HTML}{C24E24}
\definecolor{ink}{HTML}{1A3456}
\usepackage[hidelinks]{hyperref}
\newtheorem{proposition}{Proposition}
\newcommand{\one}{\bm{1}}
\newcommand{\NV}{\mathrm{NV}}
\newcommand{\MLV}{\mathrm{MLV}}
\newcommand{\IVNV}{\mathrm{IVNV}}
\newcommand{\diag}{\operatorname{diag}}
\title{Maximum-Likelihood Value:\\A Currency-Independent Standard of Value from Relative Market Prices}
\author{Tomonori Kanno\thanks{VLUE Inc. and Graduate School of Engineering, The University of Tokyo. The author is the CEO of VLUE Inc., which is developing commercial applications of the proposed measure of value.}}
\date{December 2026}
\newcommand{\tr}{\operatorname{tr}}
\newcommand{\Ty}{\mathcal T}
\newcommand{\R}{\mathbb R}
\newcommand{\V}{\operatorname{Var}}
\newcommand{\Cov}{\operatorname{Cov}}
\definecolor{nv}{HTML}{138143}
\definecolor{ivnv}{HTML}{009BB2}
\definecolor{mlv}{HTML}{1748A4}
\definecolor{usd}{HTML}{BB203B}
\definecolor{jpy}{HTML}{E36A12}
\definecolor{chf}{HTML}{C69A00}
\newcommand{\GeometryPlot}{%
\begingroup\setlength{\unitlength}{1mm}\sffamily\small\begin{picture}(154,42)%
\put(25.00,39.00){\color{ink}\makebox(0,0)[]{\textbf{NV}   $I$}}%
{\color{gray}\linethickness{0.40pt}\polyline(4.00,18.00)(46.00,18.00)}%
{\color{gray}\linethickness{0.40pt}\polyline(25.00,2.00)(25.00,34.00)}%
\put(47.00,16.00){\color{ink}\makebox(0,0)[]{$v_1$}}%
\put(22.00,33.00){\color{ink}\makebox(0,0)[]{$v_2$}}%
{\color{nv}\linethickness{1.10pt}\polyline(35.47,18.00)(35.45,18.55)(35.41,19.09)(35.34,19.64)(35.24,20.18)(35.11,20.71)(34.95,21.23)(34.77,21.75)(34.56,22.26)(34.32,22.75)(34.06,23.23)(33.78,23.70)(33.47,24.15)(33.13,24.59)(32.78,25.00)(32.40,25.40)(32.00,25.78)(31.59,26.13)(31.15,26.47)(30.70,26.78)(30.23,27.06)(29.75,27.32)(29.26,27.56)(28.75,27.77)(28.23,27.95)(27.71,28.11)(27.18,28.24)(26.64,28.34)(26.09,28.41)(25.55,28.45)(25.00,28.47)(24.45,28.45)(23.91,28.41)(23.36,28.34)(22.82,28.24)(22.29,28.11)(21.77,27.95)(21.25,27.77)(20.74,27.56)(20.25,27.32)(19.77,27.06)(19.30,26.78)(18.85,26.47)(18.41,26.13)(18.00,25.78)(17.60,25.40)(17.22,25.00)(16.87,24.59)(16.53,24.15)(16.22,23.70)(15.94,23.23)}%
{\color{nv}\linethickness{1.10pt}\polyline(15.94,23.23)(15.68,22.75)(15.44,22.26)(15.23,21.75)(15.05,21.23)(14.89,20.71)(14.76,20.18)(14.66,19.64)(14.59,19.09)(14.55,18.55)(14.53,18.00)(14.55,17.45)(14.59,16.91)(14.66,16.36)(14.76,15.82)(14.89,15.29)(15.05,14.77)(15.23,14.25)(15.44,13.74)(15.68,13.25)(15.94,12.77)(16.22,12.30)(16.53,11.85)(16.87,11.41)(17.22,11.00)(17.60,10.60)(18.00,10.22)(18.41,9.87)(18.85,9.53)(19.30,9.22)(19.77,8.94)(20.25,8.68)(20.74,8.44)(21.25,8.23)(21.77,8.05)(22.29,7.89)(22.82,7.76)(23.36,7.66)(23.91,7.59)(24.45,7.55)(25.00,7.53)(25.55,7.55)(26.09,7.59)(26.64,7.66)(27.18,7.76)(27.71,7.89)(28.23,8.05)(28.75,8.23)(29.26,8.44)(29.75,8.68)(30.23,8.94)}%
{\color{nv}\linethickness{1.10pt}\polyline(30.23,8.94)(30.70,9.22)(31.15,9.53)(31.59,9.87)(32.00,10.22)(32.40,10.60)(32.78,11.00)(33.13,11.41)(33.47,11.85)(33.78,12.30)(34.06,12.77)(34.32,13.25)(34.56,13.74)(34.77,14.25)(34.95,14.77)(35.11,15.29)(35.24,15.82)(35.34,16.36)(35.41,16.91)(35.45,17.45)(35.47,18.00)}%
{\color{ink}\linethickness{0.85pt}\polyline(23.67,1.87)(46.09,24.29)}%
{\color{nv}\linethickness{0.55pt}\polyline(32.40,10.60)(40.00,6.40)}%
\put(25.00,18.00){\color{ink}\circle*{1.9}}%
\put(32.40,10.60){\color{nv}\circle*{1.9}}%
\put(39.40,4.00){\color{nv}\makebox(0,0)[]{\footnotesize $(1.00,-1.00)$}}%
\put(77.00,39.00){\color{ink}\makebox(0,0)[]{\textbf{IVNV}   $\mathrm{diag}(4,1)$}}%
{\color{gray}\linethickness{0.40pt}\polyline(56.00,18.00)(98.00,18.00)}%
{\color{gray}\linethickness{0.40pt}\polyline(77.00,2.00)(77.00,34.00)}%
\put(99.00,16.00){\color{ink}\makebox(0,0)[]{$v_1$}}%
\put(74.00,33.00){\color{ink}\makebox(0,0)[]{$v_2$}}%
{\color{ivnv}\linethickness{1.10pt}\polyline(90.24,18.00)(90.22,18.35)(90.17,18.69)(90.07,19.04)(89.95,19.38)(89.79,19.71)(89.59,20.05)(89.36,20.37)(89.09,20.69)(88.79,21.00)(88.46,21.31)(88.10,21.60)(87.71,21.89)(87.29,22.17)(86.84,22.43)(86.36,22.68)(85.86,22.92)(85.33,23.14)(84.78,23.35)(84.21,23.55)(83.62,23.73)(83.01,23.90)(82.38,24.05)(81.74,24.18)(81.09,24.29)(80.43,24.39)(79.75,24.47)(79.07,24.54)(78.38,24.58)(77.69,24.61)(77.00,24.62)(76.31,24.61)(75.62,24.58)(74.93,24.54)(74.25,24.47)(73.57,24.39)(72.91,24.29)(72.26,24.18)(71.62,24.05)(70.99,23.90)(70.38,23.73)(69.79,23.55)(69.22,23.35)(68.67,23.14)(68.14,22.92)(67.64,22.68)(67.16,22.43)(66.71,22.17)(66.29,21.89)(65.90,21.60)(65.54,21.31)}%
{\color{ivnv}\linethickness{1.10pt}\polyline(65.54,21.31)(65.21,21.00)(64.91,20.69)(64.64,20.37)(64.41,20.05)(64.21,19.71)(64.05,19.38)(63.93,19.04)(63.83,18.69)(63.78,18.35)(63.76,18.00)(63.78,17.65)(63.83,17.31)(63.93,16.96)(64.05,16.62)(64.21,16.29)(64.41,15.95)(64.64,15.63)(64.91,15.31)(65.21,15.00)(65.54,14.69)(65.90,14.40)(66.29,14.11)(66.71,13.83)(67.16,13.57)(67.64,13.32)(68.14,13.08)(68.67,12.86)(69.22,12.65)(69.79,12.45)(70.38,12.27)(70.99,12.10)(71.62,11.95)(72.26,11.82)(72.91,11.71)(73.57,11.61)(74.25,11.53)(74.93,11.46)(75.62,11.42)(76.31,11.39)(77.00,11.38)(77.69,11.39)(78.38,11.42)(79.07,11.46)(79.75,11.53)(80.43,11.61)(81.09,11.71)(81.74,11.82)(82.38,11.95)(83.01,12.10)(83.62,12.27)}%
{\color{ivnv}\linethickness{1.10pt}\polyline(83.62,12.27)(84.21,12.45)(84.78,12.65)(85.33,12.86)(85.86,13.08)(86.36,13.32)(86.84,13.57)(87.29,13.83)(87.71,14.11)(88.10,14.40)(88.46,14.69)(88.79,15.00)(89.09,15.31)(89.36,15.63)(89.59,15.95)(89.79,16.29)(89.95,16.62)(90.07,16.96)(90.17,17.31)(90.22,17.65)(90.24,18.00)}%
{\color{ink}\linethickness{0.85pt}\polyline(75.67,1.87)(98.09,24.29)}%
{\color{ivnv}\linethickness{0.55pt}\polyline(88.84,15.04)(92.00,6.40)}%
\put(77.00,18.00){\color{ink}\circle*{1.9}}%
\put(88.84,15.04){\color{ivnv}\circle*{1.9}}%
\put(91.40,4.00){\color{ivnv}\makebox(0,0)[]{\footnotesize $(1.60,-0.40)$}}%
\put(129.00,39.00){\color{ink}\makebox(0,0)[]{\textbf{MLV}   $\Sigma_{12}=1.2$}}%
{\color{gray}\linethickness{0.40pt}\polyline(108.00,18.00)(150.00,18.00)}%
{\color{gray}\linethickness{0.40pt}\polyline(129.00,2.00)(129.00,34.00)}%
\put(151.00,16.00){\color{ink}\makebox(0,0)[]{$v_1$}}%
\put(126.00,33.00){\color{ink}\makebox(0,0)[]{$v_2$}}%
{\color{mlv}\linethickness{1.10pt}\polyline(147.36,23.51)(147.33,23.88)(147.26,24.24)(147.13,24.59)(146.96,24.91)(146.73,25.22)(146.46,25.51)(146.14,25.77)(145.77,26.02)(145.36,26.24)(144.90,26.44)(144.40,26.62)(143.85,26.77)(143.27,26.90)(142.64,27.01)(141.98,27.09)(141.28,27.14)(140.55,27.17)(139.79,27.18)(139.00,27.16)(138.18,27.11)(137.33,27.04)(136.47,26.95)(135.58,26.83)(134.67,26.69)(133.75,26.52)(132.82,26.33)(131.87,26.11)(130.92,25.88)(129.96,25.62)(129.00,25.34)(128.04,25.04)(127.08,24.73)(126.13,24.39)(125.18,24.04)(124.25,23.67)(123.33,23.28)(122.42,22.88)(121.53,22.47)(120.67,22.04)(119.82,21.61)(119.00,21.16)(118.21,20.70)(117.45,20.24)(116.72,19.77)(116.02,19.30)(115.36,18.82)(114.73,18.34)(114.15,17.86)(113.60,17.38)(113.10,16.90)}%
{\color{mlv}\linethickness{1.10pt}\polyline(113.10,16.90)(112.64,16.43)(112.23,15.96)(111.86,15.49)(111.54,15.03)(111.27,14.58)(111.04,14.14)(110.87,13.71)(110.74,13.29)(110.67,12.88)(110.64,12.49)(110.67,12.12)(110.74,11.76)(110.87,11.41)(111.04,11.09)(111.27,10.78)(111.54,10.49)(111.86,10.23)(112.23,9.98)(112.64,9.76)(113.10,9.56)(113.60,9.38)(114.15,9.23)(114.73,9.10)(115.36,8.99)(116.02,8.91)(116.72,8.86)(117.45,8.83)(118.21,8.82)(119.00,8.84)(119.82,8.89)(120.67,8.96)(121.53,9.05)(122.42,9.17)(123.33,9.31)(124.25,9.48)(125.18,9.67)(126.13,9.89)(127.08,10.12)(128.04,10.38)(129.00,10.66)(129.96,10.96)(130.92,11.27)(131.87,11.61)(132.82,11.96)(133.75,12.33)(134.67,12.72)(135.58,13.12)(136.47,13.53)(137.33,13.96)(138.18,14.39)}%
{\color{mlv}\linethickness{1.10pt}\polyline(138.18,14.39)(139.00,14.84)(139.79,15.30)(140.55,15.76)(141.28,16.23)(141.98,16.70)(142.64,17.18)(143.27,17.66)(143.85,18.14)(144.40,18.62)(144.90,19.10)(145.36,19.57)(145.77,20.04)(146.14,20.51)(146.46,20.97)(146.73,21.42)(146.96,21.86)(147.13,22.29)(147.26,22.71)(147.33,23.12)(147.36,23.51)}%
{\color{ink}\linethickness{0.85pt}\polyline(127.67,1.87)(150.09,24.29)}%
{\color{mlv}\linethickness{0.55pt}\polyline(144.94,19.14)(144.00,6.40)}%
\put(129.00,18.00){\color{ink}\circle*{1.9}}%
\put(144.94,19.14){\color{mlv}\circle*{1.9}}%
\put(143.40,4.00){\color{mlv}\makebox(0,0)[]{\footnotesize $(2.15,0.15)$}}%
\end{picture}\endgroup}

\newcommand{\SeriesPlot}{%
\begingroup\setlength{\unitlength}{1mm}\sffamily\small
\endgroup}

\newcommand{\CurvePlot}{%
\begingroup\setlength{\unitlength}{1mm}\sffamily\small\begin{picture}(154,69)%
\put(2.00,67.00){\color{ink}\makebox(0,0)[l]{RMSE (bp)}}%
{\color{mlv}\linethickness{1.40pt}\polyline(70.00,67.00)(80.00,67.00)}%
\put(82.00,67.00){\color{mlv}\makebox(0,0)[l]{MLV}}%
{\color{rust}\linethickness{1.15pt}\polyline(99.00,67.00)(99.97,67.00)}%
{\color{rust}\linethickness{1.15pt}\polyline(100.62,67.00)(101.60,67.00)}%
{\color{rust}\linethickness{1.15pt}\polyline(102.25,67.00)(103.22,67.00)}%
{\color{rust}\linethickness{1.15pt}\polyline(103.88,67.00)(104.85,67.00)}%
{\color{rust}\linethickness{1.15pt}\polyline(105.50,67.00)(106.47,67.00)}%
{\color{rust}\linethickness{1.15pt}\polyline(107.12,67.00)(108.10,67.00)}%
{\color{rust}\linethickness{1.15pt}\polyline(108.75,67.00)(109.72,67.00)}%
{\color{rust}\linethickness{1.15pt}\polyline(110.38,67.00)(111.35,67.00)}%
\put(114.00,67.00){\color{rust}\makebox(0,0)[l]{Oracle}}%
\put(9.00,10.00){\color{ink}\makebox(0,0)[r]{0}}%
{\color{gray!40}\linethickness{0.45pt}\polyline(12.00,10.00)(150.00,10.00)}%
\put(9.00,18.70){\color{ink}\makebox(0,0)[r]{10}}%
{\color{gray!40}\linethickness{0.45pt}\polyline(12.00,18.70)(150.00,18.70)}%
\put(9.00,27.40){\color{ink}\makebox(0,0)[r]{20}}%
{\color{gray!40}\linethickness{0.45pt}\polyline(12.00,27.40)(150.00,27.40)}%
\put(9.00,36.10){\color{ink}\makebox(0,0)[r]{30}}%
{\color{gray!40}\linethickness{0.45pt}\polyline(12.00,36.10)(150.00,36.10)}%
\put(9.00,44.80){\color{ink}\makebox(0,0)[r]{40}}%
{\color{gray!40}\linethickness{0.45pt}\polyline(12.00,44.80)(150.00,44.80)}%
\put(9.00,53.50){\color{ink}\makebox(0,0)[r]{50}}%
{\color{gray!40}\linethickness{0.45pt}\polyline(12.00,53.50)(150.00,53.50)}%
\put(9.00,62.20){\color{ink}\makebox(0,0)[r]{60}}%
{\color{gray!40}\linethickness{0.45pt}\polyline(12.00,62.20)(150.00,62.20)}%
{\color{rust}\linethickness{1.15pt}\polyline(18.00,51.10)(19.88,50.19)}%
{\color{rust}\linethickness{1.15pt}\polyline(21.12,49.59)(23.00,48.69)}%
{\color{rust}\linethickness{1.15pt}\polyline(24.25,48.09)(26.12,47.18)}%
{\color{rust}\linethickness{1.15pt}\polyline(27.38,46.58)(29.25,45.68)}%
{\color{rust}\linethickness{1.15pt}\polyline(30.50,45.08)(32.38,44.18)}%
{\color{rust}\linethickness{1.15pt}\polyline(33.62,43.57)(35.50,42.67)}%
{\color{rust}\linethickness{1.15pt}\polyline(36.75,42.07)(38.62,41.17)}%
{\color{rust}\linethickness{1.15pt}\polyline(39.88,40.56)(41.75,39.66)}%
{\color{rust}\linethickness{1.15pt}\polyline(43.00,39.06)(44.88,38.42)}%
{\color{rust}\linethickness{1.15pt}\polyline(46.12,38.00)(48.00,37.36)}%
{\color{rust}\linethickness{1.15pt}\polyline(49.25,36.93)(51.12,36.29)}%
{\color{rust}\linethickness{1.15pt}\polyline(52.38,35.87)(54.25,35.23)}%
{\color{rust}\linethickness{1.15pt}\polyline(55.50,34.80)(57.38,34.17)}%
{\color{rust}\linethickness{1.15pt}\polyline(58.62,33.74)(60.50,33.10)}%
{\color{rust}\linethickness{1.15pt}\polyline(61.75,32.68)(63.62,32.04)}%
{\color{rust}\linethickness{1.15pt}\polyline(64.88,31.61)(66.75,30.97)}%
{\color{rust}\linethickness{1.15pt}\polyline(68.00,30.55)(69.88,30.10)}%
{\color{rust}\linethickness{1.15pt}\polyline(71.12,29.80)(73.00,29.34)}%
{\color{rust}\linethickness{1.15pt}\polyline(74.25,29.04)(76.12,28.59)}%
{\color{rust}\linethickness{1.15pt}\polyline(77.38,28.29)(79.25,27.84)}%
{\color{rust}\linethickness{1.15pt}\polyline(80.50,27.54)(82.38,27.09)}%
{\color{rust}\linethickness{1.15pt}\polyline(83.62,26.79)(85.50,26.34)}%
{\color{rust}\linethickness{1.15pt}\polyline(86.75,26.03)(88.62,25.58)}%
{\color{rust}\linethickness{1.15pt}\polyline(89.88,25.28)(91.75,24.83)}%
{\color{rust}\linethickness{1.15pt}\polyline(93.00,24.53)(94.88,24.21)}%
{\color{rust}\linethickness{1.15pt}\polyline(96.12,24.00)(98.00,23.68)}%
{\color{rust}\linethickness{1.15pt}\polyline(99.25,23.47)(101.12,23.15)}%
{\color{rust}\linethickness{1.15pt}\polyline(102.38,22.93)(104.25,22.61)}%
{\color{rust}\linethickness{1.15pt}\polyline(105.50,22.40)(107.38,22.08)}%
{\color{rust}\linethickness{1.15pt}\polyline(108.62,21.87)(110.50,21.55)}%
{\color{rust}\linethickness{1.15pt}\polyline(111.75,21.34)(113.62,21.02)}%
{\color{rust}\linethickness{1.15pt}\polyline(114.88,20.81)(116.75,20.49)}%
{\color{rust}\linethickness{1.15pt}\polyline(118.00,20.27)(119.88,20.05)}%
{\color{rust}\linethickness{1.15pt}\polyline(121.12,19.90)(123.00,19.67)}%
{\color{rust}\linethickness{1.15pt}\polyline(124.25,19.52)(126.12,19.30)}%
{\color{rust}\linethickness{1.15pt}\polyline(127.38,19.15)(129.25,18.92)}%
{\color{rust}\linethickness{1.15pt}\polyline(130.50,18.77)(132.38,18.54)}%
{\color{rust}\linethickness{1.15pt}\polyline(133.62,18.39)(135.50,18.17)}%
{\color{rust}\linethickness{1.15pt}\polyline(136.75,18.02)(138.62,17.79)}%
{\color{rust}\linethickness{1.15pt}\polyline(139.88,17.64)(141.75,17.42)}%
{\color{mlv}\linethickness{1.40pt}\polyline(18.00,52.34)(43.00,39.73)(68.00,30.91)(93.00,25.10)(118.00,20.93)(143.00,18.25)}%
{\color{mlv!75}\linethickness{1.00pt}\polyline(18.00,51.23)(18.00,53.87)}%
{\color{mlv!75}\linethickness{0.85pt}\polyline(16.20,51.23)(19.80,51.23)}%
{\color{mlv!75}\linethickness{0.85pt}\polyline(16.20,53.87)(19.80,53.87)}%
\put(18.00,52.34){\color{mlv}\circle*{1.9}}%
\put(18.00,6.00){\color{ink}\makebox(0,0)[]{4}}%
\put(21.00,56.04){\color{mlv}\makebox(0,0)[l]{48.7}}%
{\color{mlv!75}\linethickness{1.00pt}\polyline(43.00,38.71)(43.00,41.10)}%
{\color{mlv!75}\linethickness{0.85pt}\polyline(41.20,38.71)(44.80,38.71)}%
{\color{mlv!75}\linethickness{0.85pt}\polyline(41.20,41.10)(44.80,41.10)}%
\put(43.00,39.73){\color{mlv}\circle*{1.9}}%
\put(43.00,6.00){\color{ink}\makebox(0,0)[]{8}}%
\put(46.00,43.43){\color{mlv}\makebox(0,0)[l]{34.2}}%
{\color{mlv!75}\linethickness{1.00pt}\polyline(68.00,30.39)(68.00,31.90)}%
{\color{mlv!75}\linethickness{0.85pt}\polyline(66.20,30.39)(69.80,30.39)}%
{\color{mlv!75}\linethickness{0.85pt}\polyline(66.20,31.90)(69.80,31.90)}%
\put(68.00,30.91){\color{mlv}\circle*{1.9}}%
\put(68.00,6.00){\color{ink}\makebox(0,0)[]{16}}%
\put(71.00,34.61){\color{mlv}\makebox(0,0)[l]{24.0}}%
{\color{mlv!75}\linethickness{1.00pt}\polyline(93.00,24.52)(93.00,25.56)}%
{\color{mlv!75}\linethickness{0.85pt}\polyline(91.20,24.52)(94.80,24.52)}%
{\color{mlv!75}\linethickness{0.85pt}\polyline(91.20,25.56)(94.80,25.56)}%
\put(93.00,25.10){\color{mlv}\circle*{1.9}}%
\put(93.00,6.00){\color{ink}\makebox(0,0)[]{32}}%
\put(96.00,28.80){\color{mlv}\makebox(0,0)[l]{17.4}}%
{\color{mlv!75}\linethickness{1.00pt}\polyline(118.00,20.59)(118.00,21.32)}%
{\color{mlv!75}\linethickness{0.85pt}\polyline(116.20,20.59)(119.80,20.59)}%
{\color{mlv!75}\linethickness{0.85pt}\polyline(116.20,21.32)(119.80,21.32)}%
\put(118.00,20.93){\color{mlv}\circle*{1.9}}%
\put(118.00,6.00){\color{ink}\makebox(0,0)[]{64}}%
\put(121.00,24.63){\color{mlv}\makebox(0,0)[l]{12.6}}%
{\color{mlv!75}\linethickness{1.00pt}\polyline(143.00,17.91)(143.00,18.54)}%
{\color{mlv!75}\linethickness{0.85pt}\polyline(141.20,17.91)(144.80,17.91)}%
{\color{mlv!75}\linethickness{0.85pt}\polyline(141.20,18.54)(144.80,18.54)}%
\put(143.00,18.25){\color{mlv}\circle*{1.9}}%
\put(143.00,6.00){\color{ink}\makebox(0,0)[]{128}}%
\put(146.00,21.95){\color{mlv}\makebox(0,0)[l]{9.5}}%
\put(77.00,0.60){\color{ink}\makebox(0,0)[]{Number of assets in the final step ($N$)}}%
\end{picture}\endgroup}
\begin{document}
\maketitle
\begin{abstract}
We propose a neutral measure of value derived from market prices as a candidate financial anchor for international valuation. Market prices reveal exchange ratios but leave open how to compare values across dates. We model changes in exchange value and select the most likely changes consistent with observed prices. Starting from geometric normalization, we derive Maximum-Likelihood Value (MLV) by successively incorporating differences in scale and dependence across assets. For a fixed asset selection and estimation procedure, the estimated value changes are invariant to the currency of quotation. We illustrate the calculation using currencies and global equities. While practical validation as a financial anchor remains an open task, the framework provides a way to update a common index from market prices without fixing the value of any currency or asset.
\end{abstract}
\noindent{\small\textbf{Keywords} Exchange value, numeraire, financial anchor, elliptical distributions, Tyler's M-estimator, currency index.}\par
\noindent{\small\textbf{JEL} C13, C58, E42, G11.}

\section{Introduction}
As international finance evolves and assets move across borders on blockchain networks, a common unit for evaluating positions in several currencies and other assets becomes increasingly important.\footnote{For evidence on cross-border stablecoin flows, see \cite[Fig.~6]{Reuter2025}.} Consider a firm deciding how to allocate its reserves among yen, US dollars and bitcoin. The same holdings can exhibit different volatility when measured in yen and in dollars. The choice of unit can therefore change which allocation minimizes risk. Central banks have long faced this issue in choosing the currency composition of foreign reserves.\footnote{See \cite[p.~18, Box~2]{Borio2008} on the choice of numeraire in reserve management. An institution's allocation also depends on the currencies of its liabilities and its liquidity needs.}

We aim to lay the theoretical foundations for a common measure of value across markets, a \emph{financial anchor}, without fixing the value of any particular currency or asset.\footnote{International monetary arrangements and proposals include bancor \cite[para.~4]{Keynes1943}, the SDR \cite[Definition and composition]{IMF2023} and a synthetic hegemonic currency \cite[p.~15]{Carney2019}.} We express the change in an asset's log price as the difference between two changes in log exchange value, that of the asset and that of the currency of quotation. We model these changes jointly and use maximum likelihood to estimate them subject to the observed prices.

We derive three measures from a common likelihood criterion, allowing first for differences in scale and then for dependence. Nested asset sets let us construct an index from market data by using each measure as the reference for the next step. We show that, holding asset selection fixed, the estimated changes in value are invariant to the quotation currency.
\section{Related literature}
\label{sec:literature}
What determines the value of a commodity and how that value finds expression in prices are classical questions in economics. Marx's labour theory of value, for example, relates the magnitude of a commodity's value to the labour time socially necessary for its production \cite[Vol.~I, Ch.~1, Sec.~1]{Marx1867}. We reverse the direction of inference. We take market prices as accurate observations of exchange ratios and infer changes in the exchange value of each asset from those observations.\footnote{Smith distinguishes use value from exchange value \cite[I.iv.13]{Smith1776} and defines natural and market prices separately \cite[I.vii.4, I.vii.7]{Smith1776}. See Keynes \cite[Ch.~4, Sec.~III]{Keynes1936} on units of measurement, Diewert \cite{Diewert1976} on index formulas and aggregator functions, and Shiller \cite{Shiller1998} on indexing the purchasing power of a unit of account.}

Frankel and Wei \cite[Sec.~12.2.1]{FW} quote currencies in Swiss francs to estimate implicit basket weights in East Asia. One purpose of a currency index is to measure movements in each currency independently of the quotation unit chosen by the analyst. Hovanov, Kolari and Sokolov \cite[Eq.~(3.2)]{HKS2004} construct currency indices invariant to the currency of quotation through geometric normalization. We retain this operation\footnote{See Siegmann \cite[p.~1506, Eq.~(1)]{Siegmann2004} for the equivalent geometric-mean expression.} as Normalized Value (NV) and treat currencies and equities within a common framework. By allowing first for differences in the scale of asset movements and then for dependence across assets, we derive Inverse-Variance Normalized Value (IVNV) and Maximum-Likelihood Value (MLV) from the same principle.

Siegmann \cite[Sec.~4]{Siegmann2004} questions the interpretation of variances and correlations for a stable currency basket and its out-of-sample stability. Kunkler \cite{Kunkler2023} challenges the feasibility of the original optimization problem. We derive the effect of overlap between the reference and estimation sets. Owen and Rabinovitch \cite{Owen1983} study portfolio choice under ellipticity. Section~3.5 derives the link to minimum-variance weights here.\footnote{The numeraire portfolio in \cite{Karatzas2007} uses a different criterion, the supermartingale property of relative wealth.}
\section{Exchange value and three models for its estimation}
To infer changes in exchange value from prices, we would like to know how much each asset moves and how assets move together. Yet measuring variances and correlations already requires a unit in which to express those movements. We start with NV, which requires no prior estimates of either. We measure individual scales in NV units to construct IVNV, then estimate the full pattern of joint movements in IVNV units to construct MLV.
\subsection{What an exchange ratio identifies}
Exchange value describes how much of other assets a unit of an asset commands at a given date. A consistent system of these ratios admits positive coordinates, unique up to multiplication by the same positive number at each date. Indeed, fixing the coordinate of one asset fixes every other coordinate by its ratio to that asset.
\label{sec:exchange}
Let $V_{i,t}>0$ represent the exchange value of asset $i$ in a hypothetical common unit. The market price in a quotation asset $C$ is
\begin{equation}
 P_{i,t}^{(C)}=\frac{V_{i,t}}{V_{C,t}}.
 \label{eq:relative}
\end{equation}
The eligible universe comprises internationally tradable assets with frequent price observations, under the law of one price and no exchange arbitrage.\footnote{Liquid equities and other globally accessible instruments may qualify. Ideal exchange ratios are positive, reciprocal and transitive: $P_i^{(j)}P_j^{(k)}=P_i^{(k)}$. This excludes triangular exchange arbitrage, not all kinds of arbitrage. Update frequency must suit the estimation horizon; asynchronous quotes, costs, segmentation and errors can violate the idealization.}
Define the one-period log changes in price and exchange value by
\[
p_{i,t}^{(C)}=\log\frac{P_{i,t}^{(C)}}{P_{i,t-1}^{(C)}},\qquad
v_{i,t}=\log\frac{V_{i,t}}{V_{i,t-1}},\qquad c_t=v_{C,t}.
\]
Here $c_t$ is the log change in the exchange value of the quotation currency $C$. Equation~\eqref{eq:relative} gives
\begin{equation}
 \bm p_t^{(C)}=\bm v_t-c_t\one ,
 \label{eq:obs}
\end{equation}
where $\one$ is the vector of ones. Adding a common sequence to $\bm v_t$ and $c_t$ leaves $\bm p_t^{(C)}$ unchanged, so normalization is necessary, regardless of asset count.

For a reference $I$ whose log return in $C$ is $r_{I,t}^{(C)}$, the asset returns in $I$ units are
\begin{equation}
 \bm x_t^{(I)}=\bm p_t^{(C)}-r_{I,t}^{(C)}\one .
 \label{eq:convert}
\end{equation}
Set $r_{I,t}^{(C)}=w_t^\top\bm p_t^{(C)}$, with $\one^\top w_t=1$ and past-only weights. With invariant weights, a change from $C$ to $C'$ subtracts the same log return of $C'$ in $C$ from both terms in \eqref{eq:convert}.

\subsection{Choosing among changes consistent with prices}
Suppress time and quotation superscripts. On a set $J$ of $d$ assets, the data determine a line of possible value changes. For any proposed change $s$ of the quotation asset, write
\begin{equation}
 \mathcal L(p_J)=\{v_J(s)=p_J+s\one_d:s\in\R\},\qquad
 v_i(s)-v_j(s)=p_i-p_j .
\end{equation}
For example, a log price increase of $0.02$ can reflect $(v_i,c)=(0.02,0)$ or $(0,-0.02)$. Every point on the line preserves every observed difference. A model selects one point. If the selected coordinate is $\widehat c$, the estimated asset changes are $p_J+\widehat c\one$ and the reference return in the quotation asset is $-\widehat c$.

Conditional on past information, assume an elliptical density with center zero and scatter $H\succ0$. Motivated by market efficiency, we assume that past information gives no directional signal at short horizons. Normalize the strictly decreasing generator by $\int_{\R^d}\varphi_d(x^\top x)\,dx=1$ and evaluate the density on the feasible line.
\begin{equation}\label{eq:line}
 L_J(s;p_J,H)=|H|^{-1/2}\varphi_d\!\left(Q_H(s)\right),\qquad
 Q_H(s)=(p_J+s\one_d)^\top H^{-1}(p_J+s\one_d).
\end{equation}
With an external quotation asset and $s$ a fixed location parameter, this is the likelihood of the observed vector. When the quotation asset is included in $J$, the same maximization gives the conditional mode of its change given all observed differences.\footnote{In this case $p_C=0$. The transformation from $v_J$ to $(v_C,(v_i-v_C)_{i\ne C})$ has absolute Jacobian one. Conditioning on the differences leaves a density proportional to \eqref{eq:line} in $s=v_C$. An external stochastic quotation asset dependent on $v_J$ would require a joint model for that interpretation.}

\begin{figure}[!htb]
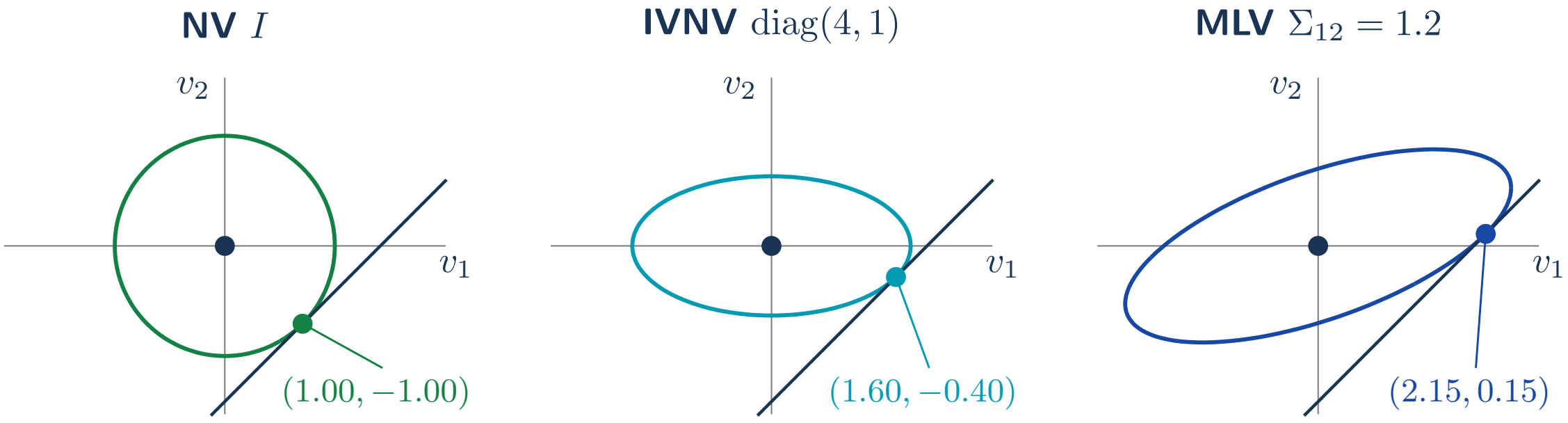
\centering
\GeometryPlot
\caption{Three interpretations of the same price change. Each contour touches the line $v_1-v_2=2$ at the estimate $(\widehat v_1,\widehat v_2)$. NV splits the difference equally. IVNV assigns more to the more volatile first asset. With positive correlation, MLV estimates that both assets rose in this example. Diagonal entries are $(1,1)$, $(4,1)$ and $(4,1)$ from left to right. Off-diagonal entries are 0, 0 and 1.2.}\label{fig:geometry}
\end{figure}

For fixed $H$, maximizing likelihood minimizes $Q_H$ along $\mathcal L(p_J)$. Among concentric ellipsoids of this shape centered at the origin, the smallest one meeting the line gives the estimate at the point of tangency (Figure~\ref{fig:geometry}). This point satisfies
\begin{equation}\label{eq:ortho}
 \widehat c_J=\arg\min_s Q_H(s),\qquad
 \one_d^\top H^{-1}(p_J+\widehat c_J\one_d)=0 .
\end{equation}
Multiplying $H$ by a positive constant rescales $Q_H$ without moving its minimum. We call this equivalence class the shape and write $H$ for a representative. At fixed $d$, keep $\varphi_d$ unchanged and enlarge the admissible class of shapes.
\begin{center}
\small
\begin{tabular}{@{}llll@{}}
\toprule
Rule & Shape $H$ & Contours & Estimated input\\
\midrule
NV & $I_d$ & Spheres & None\\
IVNV & $D=\diag(d_i)$ & Axis-aligned ellipsoids & NV marginal scales\\
MLV & $\Sigma\succ0$ & Arbitrary ellipsoids & Full shape in IVNV units\\
\bottomrule
\end{tabular}
\end{center}
A diagonal shape need not imply independence. With finite second moments, covariance is proportional to $H$, so diagonal shape implies zero cross-covariances. The likelihood argument itself needs no second moments. The later change of universe affects the dimension and may change the normalization of $\varphi_d$. It is separate from the nesting of shapes.

\clearpage
\subsection{NV under spherical symmetry}
The simplest model treats a change of a given magnitude alike across assets. It assigns no asset a larger scale and singles out no combination of assets as especially likely to move together.
Let $U$ be the full set of $M$ eligible assets. Spherical symmetry assigns the same scale to every direction. Taking $H=I_M$ in \eqref{eq:ortho} gives $\sum_{i\in U}(p_i+\widehat c_{\NV})=0$, hence
\begin{equation}
 \widehat c_{\NV}=\arg\min_{s\in\R}\sum_{i\in U}(p_i+s)^2
 =-u^\top p_U,\qquad u=M^{-1}\one_M .
\end{equation}
The fitted changes sum to zero. The reference return $r_{\NV}=-\widehat c_{\NV}$ is the log change in a geometric mean for fixed constituents. For any budget-one vector $h$ the estimation error is
\begin{equation}\label{eq:error}
 \widehat c_h-c=-h^\top v_J,\qquad
 \widehat v_J=p_J+\widehat c_h\one=v_J-\one h^\top v_J .
\end{equation}
For centered, uncorrelated changes with variances bounded by $\bar V$, the mean squared NV error is at most $\bar V/M$. If $v_i=F+\varepsilon_i$ with a common factor orthogonal to each residual, its variance remains in the error for every budget-one rule with fixed weights. Asset count alone cannot eliminate it. Appendix~\ref{app:sim} illustrates the effect of asset count on MLV estimation error in a simulated Student market.

NV needs no preliminary scale estimate. Its fitted changes $p_i-u^\top p_U$ are precisely the observations from which the next model estimates how much each asset moves.
\subsection{IVNV under diagonal shape}
A one percent move can be unusual for one asset and routine for another. The second model allows the scale of changes to vary across assets while retaining a diagonal shape.
On $B\subsetneq U$, $|B|=K$, allow the lengths of the principal axes to differ while keeping the axes aligned with the asset coordinates. Write $H=D_B=\diag(d_i)$ with $d_i>0$. The axis lengths are proportional to $\sqrt{d_i}$. Equation~\eqref{eq:ortho} becomes $\sum_{i\in B}(p_i+\widehat c_{\IVNV})/d_i=0$, giving
\begin{equation}
 \widehat c_{\IVNV}=\arg\min_s\sum_{i\in B}\frac{(p_i+s)^2}{d_i}
 =-b^\top p_B,\qquad b_i=\frac{d_i^{-1}}{\sum_{j\in B}d_j^{-1}} .
\end{equation}
The weights are proportional to inverse squared marginal scales. When variances exist, they are exactly inverse-variance weights, which explains the name IVNV. Without finite variances the same formula remains defined in terms of shape.

To estimate $d_i$ up to a common factor, first express historical changes in NV units. Fit the full Tyler shape in \eqref{eq:first} and retain only its diagonal. Subtracting NV can induce dependence, so these entries are proxies for latent squared scales. The fitted return $b^\top p_B$ provides the reference for the next stage.

\subsection{MLV under unrestricted shape}
Two assets that usually move together may be much more likely to rise together than to move in opposite directions. A diagonal shape gives these outcomes equal density for changes of the same absolute sizes. The third model allows dependence as well as differences in scale.
On $A\subsetneq B$, $|A|=N$, release the alignment constraint. With $H=\Sigma\succ0$, a principal direction can now represent joint movements of several assets. The terms off the diagonal of $\Sigma^{-1}$ enter $Q_\Sigma$ through products of changes in different assets. The generator in \eqref{eq:line} still plays the same role.
\begin{proposition}
For fixed $H$, the unique maximizer of \eqref{eq:line} and its weights are
\begin{equation}\label{eq:w}
 \boxed{\widehat c_H=-w(H)^\top p_A,\qquad
 w(H)=\frac{H^{-1}\one}{\one^\top H^{-1}\one}.}
\end{equation}
The same weights uniquely minimize $h^\top Hh$ subject to $\one^\top h=1$.
\end{proposition}
\begin{proof}
Put $m=\one^\top H^{-1}\one>0$. Completing the square gives
\[
 (p_A+s\one)^\top H^{-1}(p_A+s\one)
 =p_A^\top H^{-1}p_A-m(w^\top p_A)^2+m(s+w^\top p_A)^2 .
\]
Strict decrease gives the first claim. Since $Hw=\one/m$, for any feasible $h$ we have
\begin{equation}\label{eq:gap}
 h^\top Hh-w^\top Hw=(h-w)^\top H(h-w)\geq0 .
\end{equation}
Equality requires $h=w$.
\end{proof}
On a common asset set, $H=I,D,\Sigma$ gives NV, IVNV and MLV, respectively. When the covariance of value changes exists and is proportional to $H$, $w(H)$ gives the global minimum-variance portfolio (GMVP) weights and \eqref{eq:gap} is proportional to excess error variance. Risk need not decrease as the asset set changes.

We use $\widehat c_{\MLV,t}=\widehat c_{T_t}$. Appendix~\ref{sec:ident} gives conditions for agreement with the latent-scatter solution.
\section{Estimating shape in the preceding unit of value}
We measure historical changes in the preceding unit, which we can compute from prices without fixing the value of any asset.
Omitting part of the reference basket avoids exact linear dependence from measuring the full basket in its own unit. Ill-conditioning remains possible.

Write $\Ty_d$ for Tyler's shape estimator with center fixed at zero and trace $d$ \cite{Tyler}. Appendix~\ref{app:rank} gives the estimating equation and the effect of overlapping sets.
Before observing $p_t$, fix $A\subsetneq B\subsetneq U$. Let $I_j$ contain the last $L_j$ dates through $t-1$.
\begin{align}
&\text{\small\bfseries 1.\enspace Express returns in NV}\quad &&X_s=p_{B,s}-\one_K u^\top p_{U,s},\quad s\in I_1 \notag\\
&\text{\small\bfseries 2.\enspace Fit IVNV weights}\quad &&S_t=\Ty_K((X_s)_{s\in I_1}),\quad b_t=w(\diag S_t) \label{eq:first}\\
&\text{\small\bfseries 3.\enspace Express returns in IVNV}\quad &&Y_s=p_{A,s}-\one_N b_t^\top p_{B,s},\quad s\in I_2 \notag\\
&\text{\small\bfseries 4.\enspace Fit MLV weights}\quad &&T_t=\Ty_N((Y_s)_{s\in I_2}),\quad w_t=w(T_t) \label{eq:second}\\
&\text{\small\bfseries 5.\enspace Compute the MLV return}\quad &&r_{\MLV,t}^{(C)}=w_t^\top p_{A,t}^{(C)}=-\widehat c_{\MLV,t} \notag
\end{align}

$\diag S$ retains only the diagonal. We hold $b_t$ fixed throughout $I_2$ and leave published returns unchanged. \textbf{Only step 5 uses $p_t$. Neither stage uses it for fitting.}
\begin{proposition}[Quotation invariance]\label{prop:quotation}
For a fixed selection rule invariant to quotation, replacing each $p_{U,s}$ by $p_{U,s}+q_s\one_M$ preserves both weights and the fitted asset changes. The fitted quotation change shifts by $-q_t$.
\end{proposition}
\begin{proof}
The common additive term cancels first in $X_s$ because $\one^\top u=1$, then in $Y_s$ because the resulting $b_t$ is unchanged and sums to one. Apply $\one^\top w_t=1$ in \eqref{eq:error}.
\end{proof}

\clearpage
\section{An illustration with currencies and global equities}
We construct the index from currencies and global equities over 4,606 trading days from August 2008 to November 2026. The final 100 assets include 21 or 22 currencies. Across 309 updates, median net weights were 68.4\% in stocks and 31.6\% in currencies.\footnote{The median absolute sum of negative weights was 17.4\%. Exponentiating cumulative weighted log changes produces an index whose level generally differs from the wealth of a portfolio with the same weights.} Appendix~\ref{app:data} gives selection rules. Appendix~\ref{app:results} compares correlations within currencies and within stocks.
\begin{figure}[!htb]
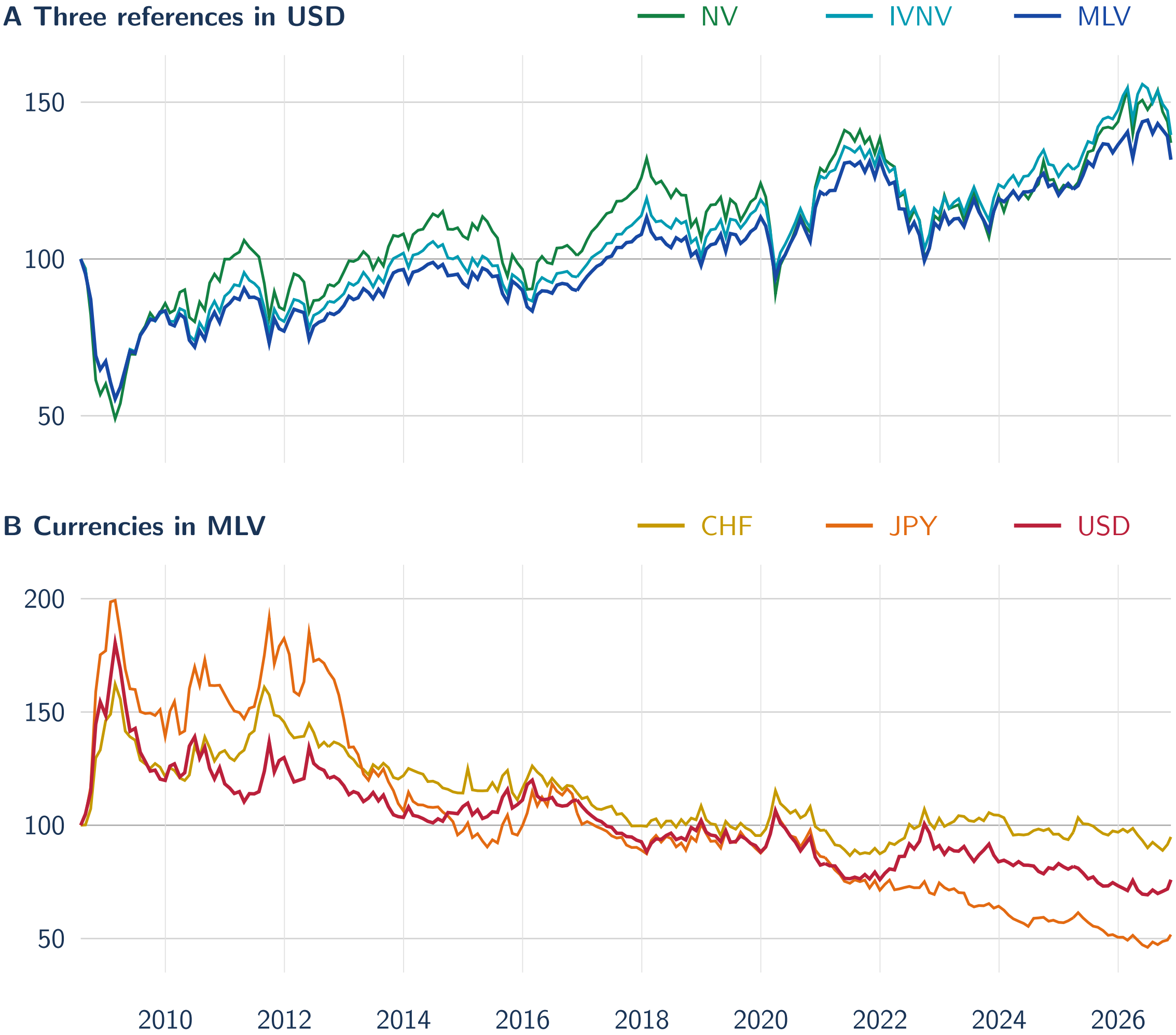
\centering
\SeriesPlot
\caption{Index levels, 31 July 2008 = 100. Each line joins month-end observations and the last observation on 20 November 2026. Panel B expresses one unit of each currency in MLV.}
\label{fig:levels}\end{figure}

The indices in Figure~\ref{fig:levels}A broadly move together, yet NV stood at 100.0 and MLV at 84.5 at the end of 2010. The reference affects the changes attributed to each currency. MLV ended the sample at 131.7 in USD and the dollar at 76.0 in MLV. The common reference cancels in the log change $y_t$ in yen per dollar.
\[
 y_t=\widehat v_{\mathrm{USD},t}-\widehat v_{\mathrm{JPY},t}.
\]
In 2022 the dollar and the yen both rose in MLV units. The dollar rose further. In July--August 2024 they moved in opposite directions. These are reference-dependent descriptions of observed changes. They do not identify the shocks that caused them.
\clearpage
\begin{table}[!htb]\centering\small
\caption{Log changes multiplied by 100. The last two columns are currency changes in MLV. The first numeric column is their difference before rounding.}
\begin{tabular}{@{}lrrr@{}}\toprule
Period & JPY per USD & USD & JPY\\
\midrule
Sep 2008--Mar 2009 & $-9.42$ & $+47.60$ & $+57.02$\\
Mar 2020 & $+0.08$ & $+10.13$ & $+10.04$\\
2022 & $+13.61$ & $+18.06$ & $+4.45$\\
Jul--Aug 2024 & $-9.96$ & $-3.38$ & $+6.58$\\
\bottomrule\end{tabular}\end{table}

From September 2008 to March 2009, both the dollar and the yen appreciated in MLV units. Falling equities accounted for much of the decline in MLV in dollar terms.\footnote{The dollar gain of $+47.60$ in Table~1 corresponds to a change of $-47.60$ in MLV in dollar terms (100 times the log change). Of 146 trading days, 140 contributed $-30.04$ from equities and $-5.72$ from currencies. On the six days with weight adjustments for delistings, the two contributions combined were $-11.84$.}

\section{Conclusion}
We have developed a framework for inferring changes in exchange value from market prices taken as observed exchange ratios. Starting from geometric normalization, we estimate scale and dependence in successive units of value. This yields MLV without holding the value of any particular asset or currency fixed. We specify the selection and estimation rules and show that, for the same assets and price history, changing the quotation currency leaves inferred changes in value unchanged. The resulting index offers one practical way to preserve this form of neutrality using available market data.

Future research will examine how replacing market price changes with changes in exchange value measured in MLV affects empirical findings and forecasts. For the same assets and dates, we can compare interpretations of cross-market comovement and sources of risk. In forecasting, we can hold the target and evaluation criterion fixed and test how the choice of input series affects out-of-sample accuracy.

A practical next step is to study sensitivity to asset selection and update rules before developing an index for regular publication. The index could provide a common unit for assessing reserve allocations and currency hedges or a reference for on-chain contracts and settlement.\footnote{Investors could, for example, hold funds between investments in a stablecoin designed to track a market-derived MLV index. Its target would be a constant value in MLV units. Tracking the index would guarantee neither a stable price in any fiat currency nor constant purchasing power. Tracking performance, reserve liquidity and redemption arrangements require separate evaluation.}
\clearpage\small
\appendix
\section{When do the weights agree?}\label{sec:ident}
Let $H_A\succ0$ be the latent covariance and $r=b^\top v_B$ the change of a fixed reference in latent units. Write $k=\Cov(v_A,r)$, $\tau^2=\V(r)$ and assume finite second moments. Then
\begin{equation}
 G=\Cov(v_A-\one r)=H_A-k\one^\top-\one k^\top+\tau^2\one\one^\top .
\end{equation}
For $G\succ0$ and $w_*=w(H_A)$, the following identity holds.
\begin{equation}
 w(G)-w_*=\big[I-w_*\one^\top\big]H_A^{-1}k,\qquad
 w(G)=w_* \iff k\in\operatorname{span}\{\one\}.
\end{equation}
Indeed, under the budget constraint the objective is $h^\top H_Ah-2h^\top k+\tau^2$. Its first-order condition is $H_Ah=k+\lambda\one$. Solving for $\lambda$ gives the identity. The result also applies to population Tyler shapes proportional to these covariances under joint ellipticity.
\par
Equal cross-covariances suffice even for a volatile reference. Relative prices alone cannot test this condition.

\section{Shape estimation and overlap}\label{app:rank}
\subsection{One shape estimator at both stages}
For a centered elliptical distribution, the direction $q=z/\|z\|$ of a nonzero observation has the angular central Gaussian law regardless of the radial generator. Its density on the sphere is proportional to $|S|^{-1/2}(q^\top S^{-1}q)^{-d/2}$. Maximizing this likelihood for independent directions with common shape gives Tyler's equation \cite{ACG}. For nonzero $z_s\in\R^d$ with prescribed center zero, let $\Ty_d(z)$ denote the positive definite solution of Tyler's equation \cite[Eq.~(4)]{FM} with trace fixed to $d$.
\begin{equation}\label{eq:ty}
 S=\frac{d}{L}\sum_{s=1}^L\frac{z_sz_s^\top}{z_s^\top S^{-1}z_s},
 \qquad\tr S=d .
\end{equation}
For $d>1$ a unique normalized solution requires and is guaranteed by fewer than $Lk/d$ observations in every $k$-dimensional linear subspace, $1\le k<d$ \cite[Thm.~2.1(3)]{FM}. In particular $L>d$ is necessary. Each summand is unchanged by rescaling its observation. This protects against large radii, but repeated directions can still cause failure. Both $b$ and $w$ are invariant to the normalization of shape.

\subsection{Why strict inclusion matters}
Let $E$ select $d$ coordinates out of $m$ and let $h$ be a budget-one vector on the larger set. The change of reference followed by selection has matrix $R=E-\one_d h^\top$.
\begin{proposition}
$R$ has full row rank if and only if some omitted coordinate has nonzero weight. In that case $RHR^\top\succ0$ for any $H\succ0$ on the parent set.
\end{proposition}
\begin{proof}
If $R^\top x=0$, then $E^\top x=h(\one^\top x)$. An omitted nonzero entry forces $\one^\top x=0$, hence $x=0$. Otherwise $h=E^\top Eh$ and $Eh$ is a nonzero left null vector. The definiteness claim follows by evaluating the quadratic form at $R^\top x$.
\end{proof}
Both parent vectors $u,b_t$ have positive entries. The proposition therefore rules out a deterministic restriction at both steps. It does not ensure sample general position, especially with overlapping windows, or good conditioning when omitted weights are small.

\subsection{An exact decomposition of the final weights}
Write $\alpha=\one^\top b_A$, $a=b_A/\alpha$ and $e=b_{B\setminus A}/(1-\alpha)$, dropping $t$. Form $Z_s=p_{A,s}-\one e^\top p_{B\setminus A,s}$ on the same $I_2$. Let $g=w(\Ty_N(Z))$ be the fit to the external component alone.
\begin{proposition}[Finite-sample overlap identity]
For $0<\alpha<1$ and a unique normalized Tyler fit on $Z$, the second stage satisfies
\begin{equation}\label{eq:mix}
 \boxed{w_t=\alpha a+(1-\alpha)g.}
\end{equation}
\end{proposition}
\begin{proof}
Set $F=I-\alpha\one a^\top$. Then $Y_s=FZ_s$ and $\det F=1-\alpha$. Substitution into \eqref{eq:ty} and uniqueness imply $T_t\propto F\Ty_N(Z)F^\top$. For $\one^\top h=1$, $F^\top h=h-\alpha a$. Thus $h\mapsto(h-\alpha a)/(1-\alpha)$ bijects the budget hyperplane onto itself. The transformed objective is proportional to the external quadratic form evaluated at this image. Its unique minimum occurs at $g$.
\end{proof}
In particular $w_t-a=(1-\alpha)(g-a)$. This is a pathwise result even when $b_t$ is estimated from overlapping data. It explains the pull toward $a$ without assigning any optimality to $\alpha$. Changing $K$ generally changes all three of $\alpha,a,g$. Across 309 updates, the coefficient $\alpha$ on the internal allocation $a$ had median 0.458 and ranged from 0.418 to 0.551.

\section{Data and selection rules}\label{app:data}
\paragraph{Observations.} A financial firm supplied the equity and FX data. The sample runs from 1 August 2008 through 20 November 2026 on US trading days. We combine local equity total returns with spot exchange-rate changes in USD. Currencies enter as spot positions without interest. The USD input is zero in USD units. Local closes and the London 4 pm fixing are asynchronous.\footnote{On local holidays the equity component is zero and FX is updated. Returns across US holidays are accumulated. Equity membership is carried forward after 30 September 2026. Proprietary instrument-level data cannot be redistributed.}

\paragraph{Representatives.} We require 900 trading days of history and select representatives before computing NV. Using identifiers valid on the preceding trading day, we retain the listing with the highest 30-day average dollar turnover per underlying issuer. This avoids counting the same claim twice across listings and limits issuer concentration across distinct share classes.\footnote{We cover developed and emerging equity markets and break ties by ascending permanent identifier. Validity dates come from a retrospective file that may differ from contemporary releases.}

We group currencies under a fixed parity to one currency, a currency board, or an official two-sided band of at most 2.25\% on either side under a fixed exchange rate policy. The arrangement must have been public and effective by the preceding trading day. EUR represents DKK and USD represents HKD throughout. We count only the representative's turnover and retain local exchange rates for equity conversion.\footnote{Grouping does not imply a constant exchange ratio. See \href{https://nationalbanken.dk/en/frequently-asked-questions/fixed-exchange-rate-policy}{Danmarks Nationalbank, FAQ on the central rate of Danish kroner} and \href{https://www.hkma.gov.hk/eng/news-and-media/press-releases/2005/05/20050518-4}{HKMA, 18 May 2005, items (a) and (b)}. One-sided floors and daily resets of central rates do not qualify. We rely on secondary classifications for 17 floating currencies.}

\paragraph{Liquidity and updates.} Equity liquidity is 30-day average dollar turnover. For each currency we use half its daily average spot turnover in the latest published BIS triennial survey \cite{BISFX}, subject to the turnover of the 300th representative equity as a floor. Coverage of separately reported currencies limits selection.\footnote{We use 24 individually reported series, exclude RUB from March 2022 and use the current database vintage with historical release dates. Survey and equity averaging periods differ. The stock data retained an upstream zero replacement of extreme changes affecting four held observations in $U$ outside $B$.} Rank both asset classes together. We use $|U|=2{,}154$--$2{,}653$, $K=300$, $N=100$, and windows of 900 and 300 sessions. There were 220 scheduled updates at 21-session intervals and 89 additional updates following delistings.\footnote{Grouping currencies reduced the median condition number of $T_t$ from about $1.06\times10^6$ to $1.48\times10^4$. The annualized standard deviation of differences in daily MLV log changes was 0.57\%. As a sensitivity check, we screened assets in descending liquidity order, excluding any whose log return difference from a retained asset had an annualized standard deviation below a threshold over 900 days. No further assets were excluded at 0.5\% or 1\%. At 2\%, CNY was excluded on account of its proximity to USD at 136 of 309 updates.} Liquidity is measured in USD. Proposition~\ref{prop:quotation} holds conditional on the selection. Converting each day's turnover before averaging can change the ranking.

\clearpage
\section{Dependence on the reference}\label{app:results}
\begin{center}\small
\begin{tabular}{@{}lrrrr@{}}\toprule
Reference & Final level & Ann. SD & Max. drawdown & Gross\\
\midrule
NV & 137.0 & 15.7\% & $-54.6$\% & 1.00\\
IVNV & 139.5 & 14.1\% & $-49.1$\% & 1.00\\
MLV & 131.7 & 14.0\% & $-48.7$\% & 1.35\\
\bottomrule\end{tabular}
\end{center}
All USD series start at 100. Annualized volatility equals the standard deviation of daily log changes times $\sqrt{252}$. Gross is the median sum of absolute weights at updates.

We use EUR, GBP, CHF, AUD, CAD, NZD, SEK and NOK. At each month-end we select the top 100 stocks by 30-day average dollar turnover from the representative list then in force (one stock per issuer). Figure~3 shows USD, JPY and MLV. We also use NV and IVNV for the same assets and dates.
\begin{figure}[!htb]
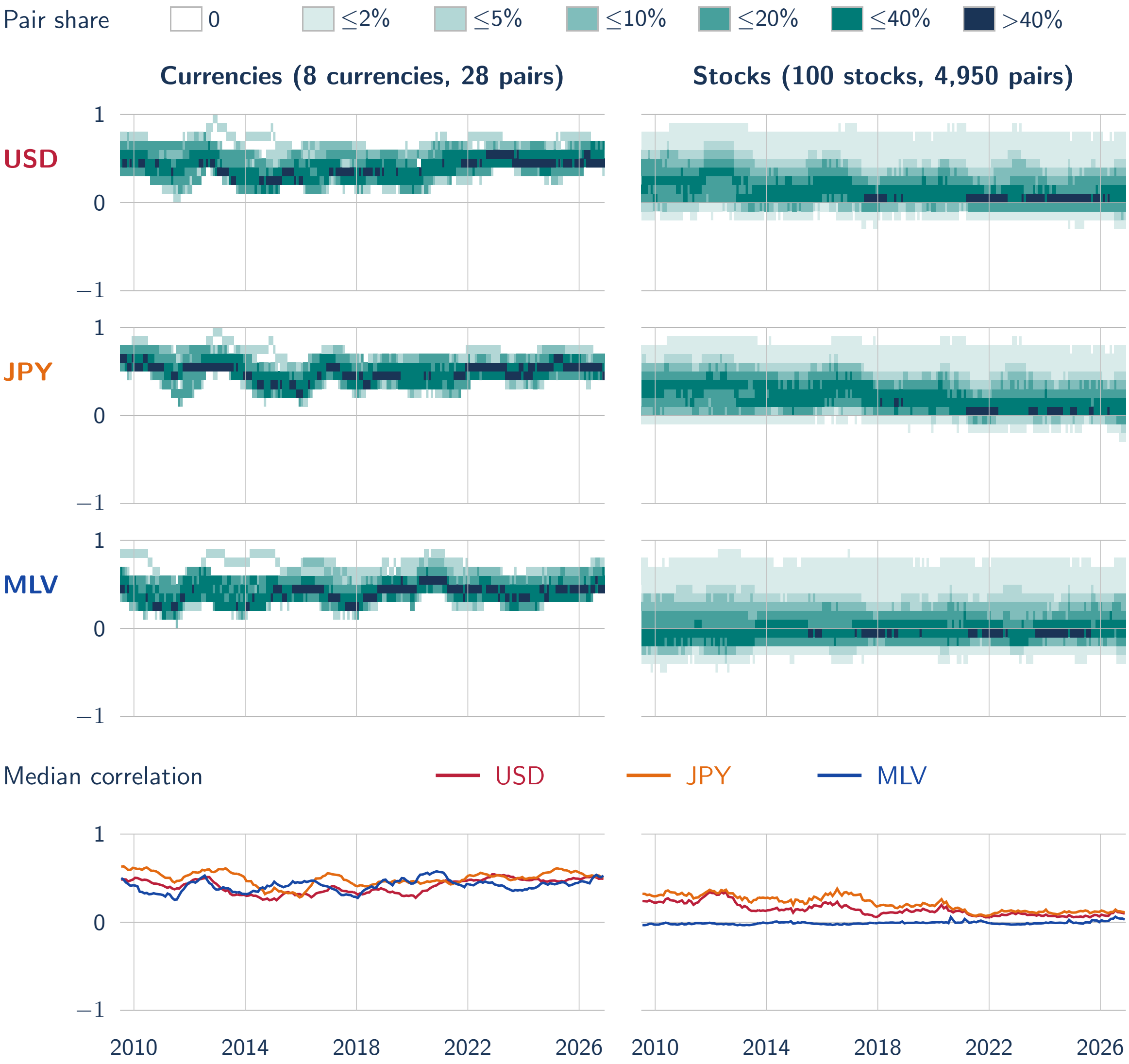
\centering
\HeatPlot
\caption{Kendall's $\tau_b$ for daily log changes between currencies (left) and individual stocks (right). Shading shows the share of pairs per 0.1 bin. Lines show medians across pairs. Monthly windows from July 2009 through 20 November 2026 retain 241--251 common days after excluding delisting adjustments from the trailing 252 trading days.}
\label{fig:rolling}\end{figure}

For stocks the MLV median was below both USD and JPY medians in all 209 windows. Medians across windows in USD, JPY, NV, IVNV and MLV were 0.129, 0.210, 0.002, $-0.013$ and $-0.010$. All three indices yield low medians. Splitting issuers in two, fitting MLV on one side and evaluating the top 100 stocks on the other gave a pooled median of $-0.003$ across both directions. Currency medians in the same five units were 0.423, 0.504, 0.483, 0.423 and 0.422. For currencies MLV was below both USD and JPY in 113 windows and above both in 49. Windows overlap. Low correlation alone does not establish accuracy.
\clearpage
\section{Student t distributions and estimation error in a simulated market}\label{app:sim}
\paragraph{What returns identify.} We consider log returns. Adding the same random variable to all changes in value, including that of the quotation currency, preserves every observed return in \eqref{eq:obs}. Student marginals for price changes alone therefore do not imply Student marginals for changes in value.

Suppose, more specifically, that the vector $Z$ of value changes, including the quotation currency, is jointly elliptical with center zero and positive definite scatter $G$. If one nondegenerate return $a^\top Z=v_i-v_C$ follows a scaled Student law with $\nu$ degrees of freedom, $Z$ is multivariate Student with the same degrees of freedom. Indeed, writing its characteristic function as $\psi(\xi^\top G \xi)$ gives, for every $b\ne0$,
\[
 \mathbb E\exp\!\left(\mathrm{i}s\,\frac{b^\top Z}{\sqrt{b^\top G b}}\right)=\psi(s^2).
\]
All projections normalized by their scatter have the same law. This includes each coordinate, and the projections determine the joint law.

\paragraph{Simulated market.} The quotation currency lies outside the estimation universe. Independently at each date we draw $Z=\sqrt{3/Q}\,z$, where $Q\sim\chi^2_5$ is independent of a centered Gaussian vector $z$ and shared by all coordinates. Standard deviations in $z$ cycle through 0.5, 1, 1.5 and 2\% for the assets and equal 1\% for the quotation currency. Consecutive disjoint pairs of assets have correlation 0.5, with all other correlations zero. Every observed log return thus has a scaled Student distribution with five degrees of freedom. Since $\mathbb E[3/Q]=1$, $Z$ and $z$ have the same covariance.

We use the first $M=4N$, $K=2N$ and $N$ assets respectively and the first 768 days and the last 384 of those days as estimation windows. We freeze the weights from \eqref{eq:first} and \eqref{eq:second} and measure the root mean squared error (RMSE) of $\widehat c_{\MLV}-c$ over 2,000 independent test days.

For comparison, with known population covariance $H_A$ of the same $N$ assets, the minimum population RMSE over linear rules with fixed weights summing to one is $(\one^\top H_A^{-1}\one)^{-1/2}$. A realized test RMSE may fall below this benchmark.
\begin{figure}[!htb]
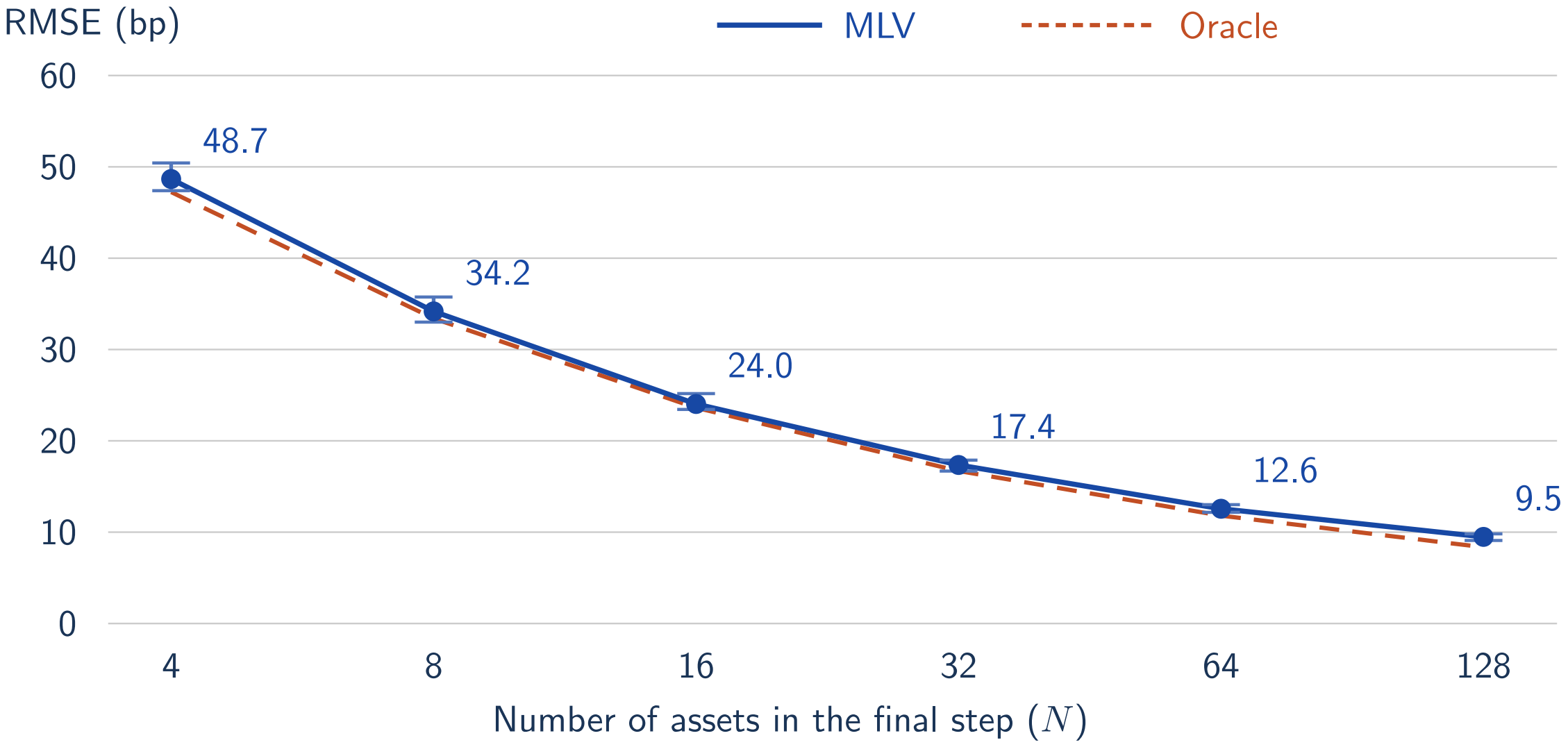
\centering
\CurvePlot
\caption{MLV error in the log value change of the quotation currency. Points show medians over 50 trials and bars span the 10th to 90th percentiles. The dashed line shows the known-covariance benchmark. One basis point equals 0.0001.}
\end{figure}

Median RMSE fell from 48.7 to 9.5 basis points. The estimation windows stay fixed as the cross section grows, and correlations are confined to pairs. By \eqref{eq:error}, a common additive shock would survive diversification. This illustration establishes neither general convergence nor superiority over other measures.

\end{document}